\documentclass[conference]{IEEEtran}
\IEEEoverridecommandlockouts

\usepackage{graphicx}
\usepackage{amsmath}
\usepackage{booktabs}
\usepackage{multirow}
\usepackage{xcolor}
\usepackage{url}
\usepackage{cite}
\newcommand{\img}[2][]{\includegraphics[#1]{\detokenize{#2}}}
\usepackage{microtype}      
\usepackage[none]{hyphenat} 

\newif\ifanonymous
\anonymousfalse

\begin{document}

\title{The PEER HELPER Training Chatbot for Scalable Peer Advisor Training in Engineering Programs}

\author{
\IEEEauthorblockN{
Yilin Zhang$^{1}$,
Bruce F. Carroll$^{1}$,
Jinnie Shin$^{2}$,
Kent J. Crippen$^{2}$
}
\IEEEauthorblockA{
$^{1}$Department of Mechanical and Aerospace Engineering, University of Florida, Gainesville, USA\\
$^{2}$College of Education, University of Florida, Gainesville, USA\\
}
\thanks{Supported by NSF Grant No.~2314772. 
Opinions are those of the authors and do not 
necessarily reflect views of NSF.}
}
\maketitle

\begin{abstract}
 
This research-to-practice full paper presents the PEER HELPER Training Chatbot, a web application powered by a large language model to support scalable peer advisor training in engineering education. Peer advising provides timely and relatable guidance, yet programs often face high turnover, uneven training quality, and limited opportunities for repeated, low-pressure standardized rehearsal. PEER HELPER addresses these challenges through scenario-based role play with simulated student personas, retrieval-augmented generation using institution-relevant advising resources, real-time talk-move intent labels, and structured debrief prompts grounded in self-regulated learning. The system operationalizes five advising talk-move categories: Goal Setting and Planning, Problem Solving and Critical Thinking, Understanding and Clarification, Feedback and Support, and Exploration and Reflection. We report formative feedback from 11 participants, including students, staff, faculty, and peer advisors, on usability, scenario realism, perceived practice value, feedback and reflection features, training flow clarity, and willingness to recommend the tool. Results suggest positive perceived usability and training value, while also identifying opportunities to improve feedback interpretability, coaching actionability, and longitudinal session review. The paper contributes a scalable, structured, and institutionally grounded training approach that can supplement human-led peer advisor preparation and motivate future cohort-scale evaluation using behavioral and interaction-log outcomes.

\end{abstract}

\begin{IEEEkeywords}
Peer mentoring; Educational technology [syn: E-learning]; Web discussions [syn: Chat]; Educational software; Self-regulated learning
\end{IEEEkeywords}

\section{Introduction}

Peer advisors serve a critical function in engineering education by providing timely, relatable guidance to students navigating rigorous coursework, professional development pathways, and the non-academic dimensions of engineering study \cite{gershenfeld2014review}. Students are often more likely to seek help from peers than from faculty \cite{newman2002}, and peer advisors can offer authentic perspectives on struggle, resource navigation, and belonging that faculty advisors may not be positioned to provide \cite{crisp2009}. Beyond supporting advisees, peer advising roles can also benefit advisors themselves through professional growth and deeper disciplinary understanding \cite{colvin2010}.

Despite these benefits, peer advising programs face a persistent structural challenge: because peer advisors are typically undergraduate students who serve for one or two academic terms before graduating or transitioning out of the role, programs experience continuous turnover that creates recurring training demand. Traditional preparation methods such as informal shadowing, role play led by facilitators, or minimal structured training are difficult to standardize and scale \cite{abeywardana2020near}. These approaches often struggle to ensure consistent preparation across cohorts, to maintain training quality without proportional increases in staff time, and to provide safe practice for the diverse student needs that advisors will encounter. This challenge is particularly salient for students who experience low self-efficacy, uncertainty about help-seeking, or concerns about belonging in engineering.

In many peer-advising programs, preparation relies on orientation sessions, informal shadowing, and facilitator-led role play. These approaches are valuable but difficult to repeat frequently or standardize at scale. PEER HELPER is designed as a supplemental practice environment, providing repeated scenario exposure and reviewable session artifacts that integrate with existing workflows rather than replacing human-led training.

The complexity of effective advising further amplifies the training need. Research on help-seeking, defined here as an advisee’s intentional effort to obtain guidance or clarification in order to navigate the multidimensional demands of a degree program, shows that students frequently avoid seeking assistance even when struggling, due to barriers such as low self-efficacy, fear of judgment, and concerns about belonging \cite{newman2002,karabenick2011}. Effective peer advisors must recognize these barriers and respond with both relational support and structured guidance, yet many enter their roles with limited preparation in these competencies. Prior work notes that peer-mentor training varies widely in structure and dosage, and interactive rehearsal with feedback is difficult to provide consistently at scale \cite{gershenfeld2014review}.

Recent advances in generative AI, particularly large language models, offer a promising pathway for scalable rehearsal training through realistic dialogue simulation \cite{mollick2023assigning}. However, applying large language models to mentor training must remain intentional and human-centered. The goal is not to replace human-led preparation, but to complement it by enabling repeatable, low-pressure practice with structured feedback and reflection. Responsible deployment also requires design choices that support factual alignment with institution-relevant resources and reliable performance under variable service conditions \cite{kasneci2023}.

This paper presents PEER HELPER, a training chatbot designed to address these challenges by translating research into a practical training intervention. The system is grounded in three complementary foundations. First, self-regulated learning (SRL) theory \cite{zimmerman2002} motivates a training flow that supports goal setting, strategy selection during practice, and reflection after practice. Second, mentoring and advising research informs the design of diverse scenarios and student personas that expose trainees to different advising demands \cite{crisp2009,colvin2010}. Third, help-seeking literature motivates conversation strategies that foster psychological safety and normalize help-seeking as a strength \cite{newman2002,karabenick2011}.

PEER HELPER provides role-play training conversations with simulated student personas and structured debrief prompts to help trainees reflect on their decisions. The design operationalizes an advising discourse framework with five SRL-inspired talk move categories: Goal Setting and Planning, Problem Solving and Critical Thinking, Understanding and Clarification, Feedback and Support, and Exploration and Reflection, to guide practice and reflection. Technically, the system includes automated classification of advisor responses into dialogue categories, retrieval-augmented generation using institution-relevant advising resources to improve grounding, and a fallback layer that supports continuity when model availability varies. The tool is intended for onboarding, rehearsal before advising shifts, and supplemental practice alongside facilitators.

The contribution of this paper is threefold. First, it presents a peer-advisor training system specifically designed for engineering education rather than a general advising or tutoring chatbot. Second, it integrates persona-based student simulation, institutionally grounded retrieval-augmented generation, and real-time talk-move classification into one unified training workflow. Third, it reports formative evidence from 11 participants across multiple stakeholder groups, including peer advisors, students, staff, and faculty, to identify design strengths and refinement priorities before cohort-scale deployment.

The intended outcomes of this research-to-practice implementation are to examine whether PEER HELPER can provide consistent, repeatable practice, support perceived preparedness, and reduce variability in training quality across cohorts. The remainder of the paper describes related work, system design and implementation, assessment methods, formative findings, and implications for transferability to similar engineering programs.

\section{Related Work}

This work draws on and contributes to four related areas: peer mentoring and peer advising training, help-seeking and affective barriers that shape advising interactions, self-regulated learning as a framework for structuring practice and reflection, and large language model-based conversational agents for educational support.

\subsection{Peer mentoring and peer advising training}

Preparation for peer advising roles typically takes one of three forms:
shadowing an experienced advisor, participating in facilitator-led role play,
or completing brief orientation workshops \cite{gershenfeld2014review, crisp2009}. Shadowing exposes newcomers to authentic interactions but provides limited opportunity for the trainee to practice responses or receive targeted feedback. Facilitator-led role play allows active rehearsal, yet scheduling constraints and facilitator availability make it difficult to offer repeated sessions at scale. Orientation workshops can standardize foundational knowledge but rarely include the kind of interactive, scenario-specific practice that builds relational and strategic competencies \cite{colvin2010}.

A common consequence is that training quality varies across cohorts and
sites, particularly in programs with annual turnover of the advising
workforce. More broadly, data-driven tools such as explainable recommender
systems have been explored to support engineering students' professional
development pathways \cite{hwang2025building}, suggesting growing interest in
scalable, technology-enhanced support within engineering programs. Our system
extends this direction by targeting the training process itself: providing
repeatable, scenario-based rehearsal with structured feedback that does not
require a facilitator to be present for every session.

\subsection{Help-seeking, belonging, and relational barriers}

Help-seeking barriers shape how peer advisors should be trained.
When advisees experience low self-efficacy or belonging uncertainty, they may present as disengaged, vague about their concerns, or reluctant to accept guidance \cite{newman2002}. Advisors who interpret such behavior as a lack of motivation rather than affective distress (emotional responses such as anxiety, frustration, or diminished confidence that interfere with help-seeking) risk responding with purely informational strategies that leave underlying barriers unaddressed \cite{karabenick2011}.

Training tools therefore need to expose advisors to these dynamics in
a controlled setting. This means providing simulated interactions where
student personas exhibit recognizable affective cues (e.g. hesitation,
deflection, or withdrawal) so that trainees can practice relational
moves (e.g. normalizing struggle, reducing perceived threat) alongside
strategic guidance (e.g. clarifying goals, planning next steps). In our design, scenario prompts and personas are constructed to foreground
the relational and strategic challenges that arise when advisees are
uncertain, anxious, or disengaged.

\subsection{Self-regulated learning and structured reflection}

SRL provides a well-established framework for organizing training around cycles of forethought, performance monitoring, and reflection \cite{zimmerman2002}. In professional training contexts, SRL-informed designs have been shown to help learners connect in-the-moment decisions to longer-term skill development by making the learning process itself an object of attention \cite{bransford2000}.

Several technology-enhanced training environments have drawn on SRL
principles. For example, intelligent tutoring systems that prompt
learners to set goals before problem solving and review performance
afterward. However, SRL-structured designs are less common in peer-advising
training contexts, where the ``performance'' phase involves dynamic, multi-turn dialogue rather than well-defined problem sets. PEER HELPER adapts the SRL cycle to this context: trainees clarify goals during persona selection (forethought), monitor their communication strategies via real-time talk-move labels during practice (performance), and review session-level analytics during debrief (reflection). This design is intended to make the SRL cycle concrete and observable within the specific demands of advising practice.

\subsection{Large language model-based conversational agents, grounding, and reliability}
Large language models have enabled conversational systems that can simulate dialogue and support interactive practice, but their use in education requires attention to accuracy, bias, and appropriate human oversight \cite{kasneci2023}. Recent work has also investigated prompting strategies for structured educational content generation, highlighting the importance of deliberate prompt design when adapting language models to pedagogical tasks \cite{amini2025prompting}. Dialogue simulations for training also benefit from designs that make interactions both plausible and instructionally useful.

While educational chatbots have been widely explored for tutoring, question answering, and general academic support \cite{kuhail2023interacting}, fewer systems are designed specifically to train advisors through repeated simulated interactions. Recent work in counseling education has explored LLM-based virtual clients for role-play practice, finding that AI-simulated sessions can provide low-pressure, flexible rehearsal environments that complement traditional facilitator-led training \cite{akkurt2025learning}. However, these systems are primarily situated in clinical or counseling contexts and do not integrate institution-specific knowledge with real-time discourse classification. PEER HELPER extends this line of work to engineering peer-advisor training by combining persona-based simulation, institutionally grounded retrieval-augmented generation, real-time talk-move classification, and structured debrief analytics.

Technically, one strategy for improving factual alignment is retrieval-augmented generation, which couples a generative model with retrieval from an external knowledge base \cite{lewis2020rag}. For role play agents, research on agent architectures highlights the value of explicit memory, reflection, and planning mechanisms for sustaining coherent behavior over time \cite{park2023agents}. Motivated by these themes, our system integrates retrieval-augmented generation using institution-relevant resources to improve grounding and employs layered fallback strategies to maintain service continuity when model availability varies.

\section{System Design and Training Workflow}
\label{sec:system_design}

PEER HELPER is a web application for scalable peer-advisor training through scenario-based role play with AI-simulated student personas (Figure~\ref{fig:onboarding}). The design is training-first: the learner workflow defines the experience, and the technical architecture is organized to support each workflow phase. PEER HELPER builds on a prior automated discourse analysis framework for peer-advising interactions, including the talk-move taxonomy and session-level analytics used for feedback and reflection~\cite{asee_peer_57031}.

\subsection{Training Workflow: SRL-Inspired Cycle}
\label{subsec:workflow}

\begin{figure*}[t]
\centering
\includegraphics[width=1.0\textwidth, height=0.32\textheight, keepaspectratio=false]{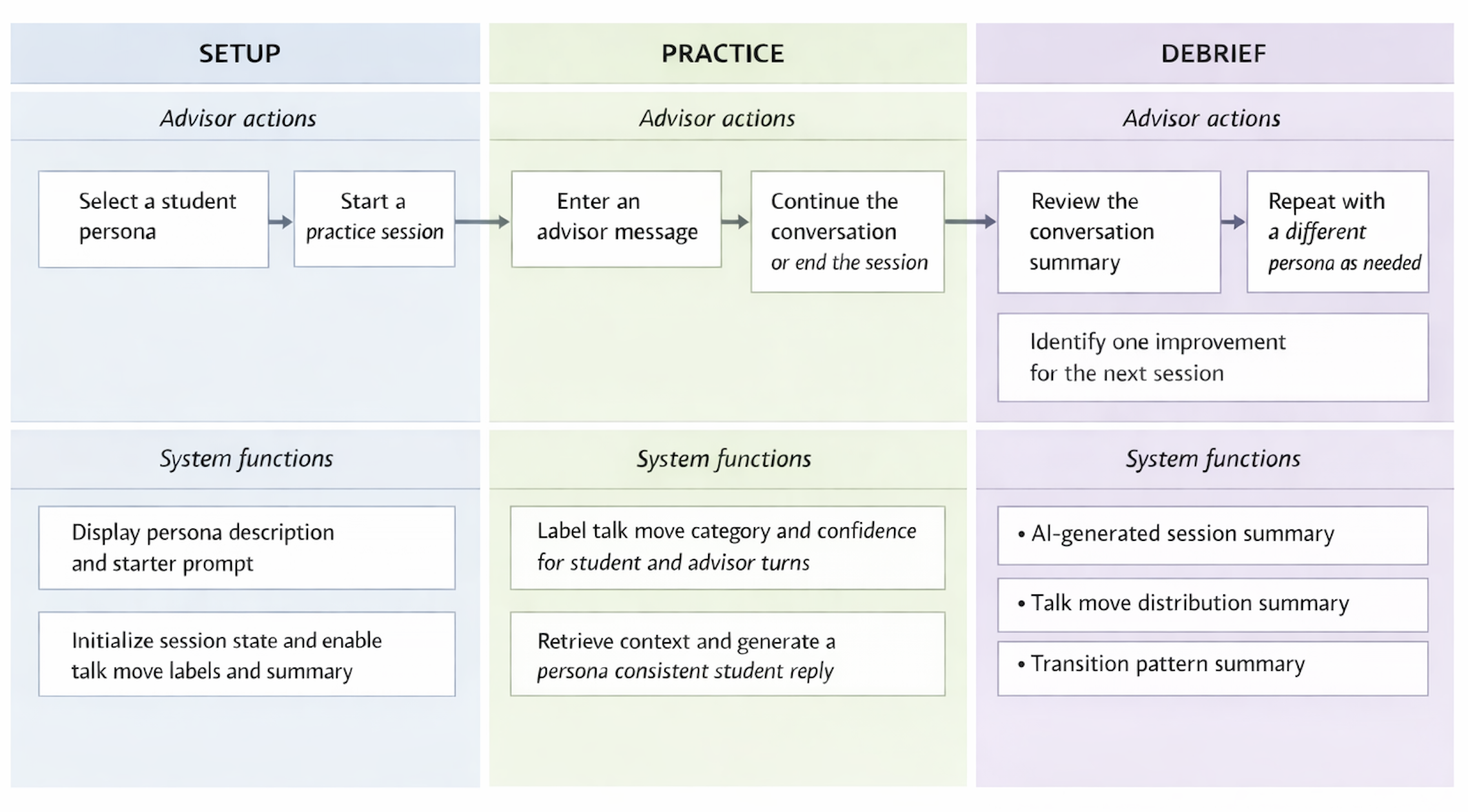}
\caption{Training workflow: three-phase SRL-inspired cycle of
Setup, Practice, and Debrief.}
\label{fig:workflow}
\end{figure*}

The training experience follows a three-phase, SRL-inspired cycle (Figure~\ref{fig:workflow}): \emph{Setup}, \emph{Practice}, and \emph{Debrief}. Rather than relying on open-ended chat alone, this structure is intended to support planning through persona context, strategy monitoring during interaction via lightweight feedback, and post-session reflection through analytics.

\subsubsection{Setup Phase}
Trainees begin by selecting one of four student personas: Alpha,
Beta, Delta, or Echo. These personas are used as training prototypes
rather than fixed labels for real students; any individual may
exhibit characteristics of multiple personas across contexts, and
advisors are trained to attend to behavioral signals rather than
assign permanent categories.

The personas were empirically derived from prior analysis of the Engineering Student Profile Survey (ESPS), a 26-item instrument developed for proactive advising research \cite{west2024towards} and administered to 306 undergraduate engineering students across three semesters. The ESPS measured two dimensions: non-cognitive attributes (self-efficacy, engineering identity, belonging, future perspective, and instrumentality) and help-seeking behaviors (instrumental, executive, threat, and avoidance). Latent class analysis, supported by exploratory factor analysis and hierarchical cluster analysis, identified a four-class solution with 84\% correct classification probability.

The four personas differ systematically across these dimensions. \emph{Alpha} (``Conflicted Developers,'' 17--37\%) presents fragile
engineering identity with elevated help-seeking anxiety. \emph{Beta}
(``At-Risk Strugglers,'' 18--26\%) shows low self-efficacy, identity, and belonging despite comparatively healthy help-seeking. \emph{Delta} (``Growth-Oriented Learners,'' 23--32\%) has moderate-to-high identity and belonging but treats help-seeking as autonomy-threatening. \emph{Echo} (``Engineering Stars,'' 30--42\%) demonstrates high non-cognitive scores and proactive help-seeking. 

Table~\ref{tab:personas} summarizes how each persona is
operationalized in PEER HELPER. During setup, the selected persona
initializes the simulated student's behavioral profile, including
affective cues, help-seeking tendency, and likely underlying
barrier. This enables trainees to plan an initial advising stance
before entering the conversation, and allows trainees to start new
sessions quickly and repeat practice with minimal overhead.

\begin{table}[t]
\centering
\caption{Student personas operationalized in PEER HELPER,
derived from latent class analysis of $n=306$ engineering
students.}
\label{tab:personas}
\begin{tabular}{p{0.14\linewidth}p{0.76\linewidth}}
\toprule
\textbf{Persona} & \textbf{Simulated student behavior in PEER HELPER} \\
\midrule
Alpha & Conflicted Developers. May engage readily but doubt
       competence or fit; responses foreground identity
       uncertainty and confidence calibration. \\[3pt]
Beta  & At-Risk Strugglers. Foregrounds anxiety and low
       confidence; safety and belonging come before
       planning. \\[3pt]
Delta & Growth-Oriented Learners. Resists directive input;
       engages more readily when support is framed
       as optional and autonomy-respecting. \\[3pt]
Echo  & Engineering Stars. Seeks challenge and long-term
       goals; routine affirmation is insufficient
       for this group. \\
\bottomrule
\end{tabular}
\end{table}

\subsubsection{Practice Phase}
Trainees engage in multi-turn dialogue with an AI-simulated student. For each turn, two processes execute to support practice:

\paragraph{Intent (talk-move) classification}
A RoBERTa-based classifier, fine-tuned on peer-mentoring dialogue \cite{asee_peer_57031}, assigns a talk-move label to each turn, including both advisor messages and AI-simulated student replies. Labels map to five categories (Goal Setting and Planning, Problem Solving and Critical Thinking, Understanding and Clarification, Feedback and Support, and Exploration and Reflection) and are displayed with a confidence score as an intent badge (e.g., ``Understanding \& Clarification -- 0.92'').

\paragraph{Persona-consistent response generation}
The system generates a simulated student response conditioned on the selected persona profile, conversation history, and, when enabled, institution-relevant retrieved resources. The persona profile specifies the student's affective cues, help-seeking tendency, and likely underlying barrier, drawing on the empirically derived persona descriptions. The simulated student may therefore display persona-consistent hesitation, deflection, overconfidence, or expressed uncertainty rather than simply answering the advisor's questions. For example, a Beta persona may respond with vague or self-doubting language until the advisor establishes psychological safety, whereas a Delta persona may resist directive suggestions while engaging more readily when support is framed as optional optimization.

Real-time labeling provides immediate, formative feedback on observable communication patterns (Figure~\ref{fig:practice_ui}) and helps trainees build shared vocabulary for reflection \cite{hattie2007}. Throughout practice, the system records turn-level artifacts (advisor and student turns, predicted labels, confidence scores, retrieval usage, and generation routes) to enable post-session analytics and evaluation.

\subsubsection{Debrief Phase}

\begin{figure*}[t]
\centering
\begin{minipage}{0.495\textwidth}
    \centering
    \includegraphics[
      width=\linewidth,
      height=0.21\textheight
    ]{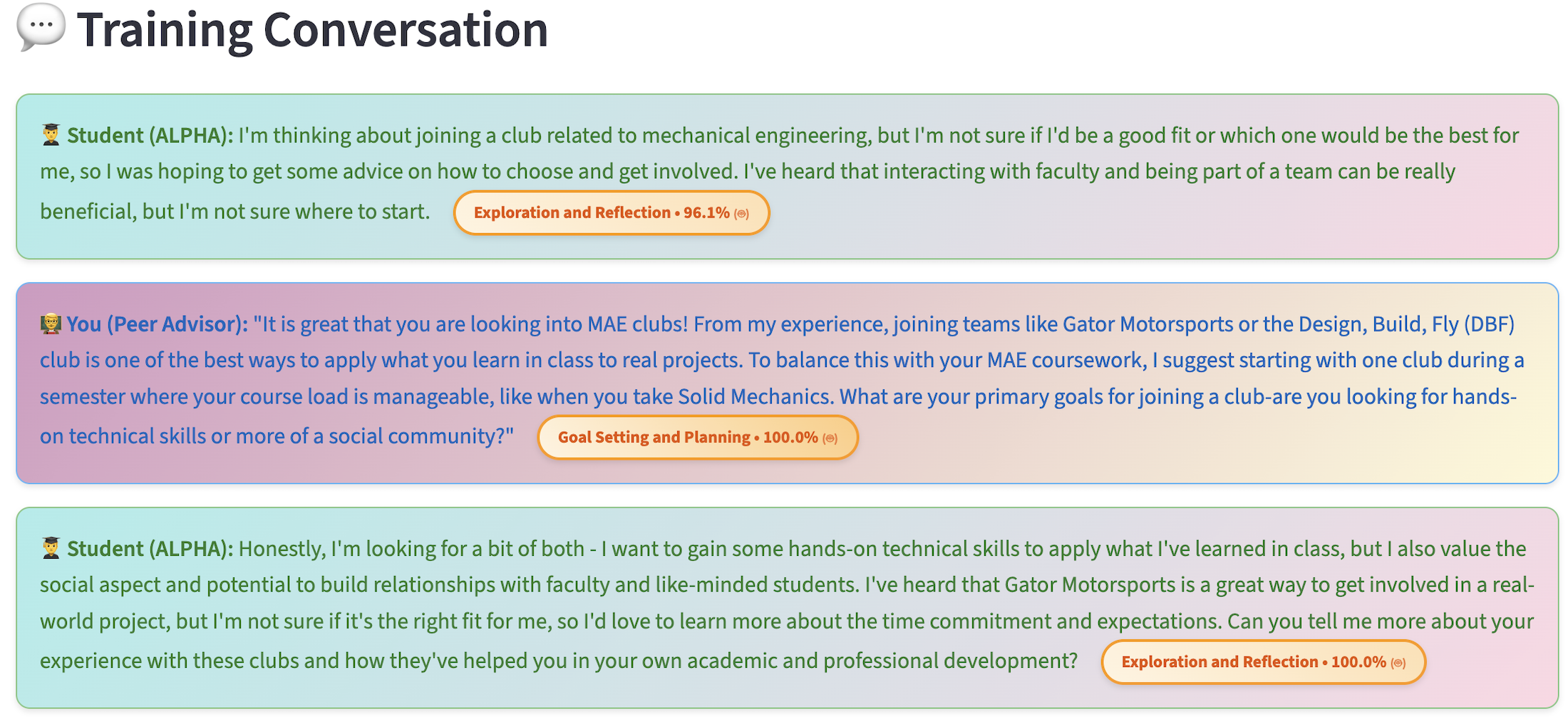}
    \caption{Practice interface with talk-move badges and confidence scores.}
    \label{fig:practice_ui}
\end{minipage}%
\begin{minipage}{0.495\textwidth}
    \centering
    \includegraphics[
      width=\linewidth,
      height=0.21\textheight
    ]{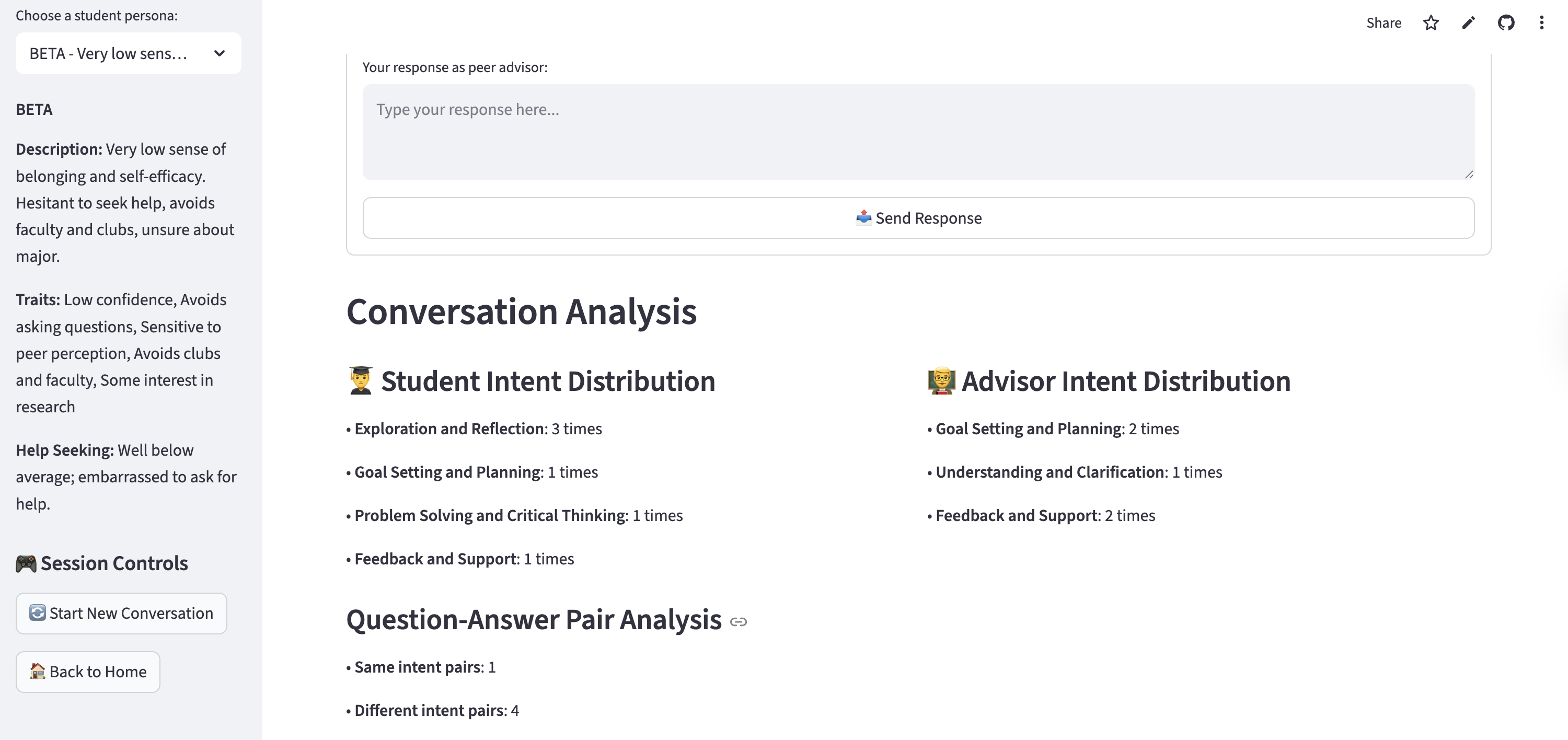}
    \caption{Debrief panel showing AI-generated session summary,
    talk-move distributions, and question-answer pair analysis.}
    \label{fig:ui-analytics}
\end{minipage}
\end{figure*}

Upon session completion, the debrief panel summarizes
conversation-level analytics to support reflection (Figure~\ref{fig:ui-analytics}). Two statistical views are provided: (1) \emph{Talk-Move
Distribution}, the frequency of each talk-move category
across the session; and (2) \emph{Transition Pattern
Analysis}, how the advisor moves between talk-move
categories over time. In addition, the system generates
a brief \emph{AI-generated session summary} that
synthesizes the student's main concerns, the advisor's
strategy patterns, and specific suggestions for
improvement into a short narrative, labeled as a
reflection prompt for trainees to evaluate with their
own judgment. Together, these views provide an evidence
basis for trainees and program staff to review strategy
balance and identify specific targets for
improvement~\cite{bransford2000}.

\begin{figure}[t]
\centering
\includegraphics[width=\linewidth, height=0.22\textheight, 
keepaspectratio=false]{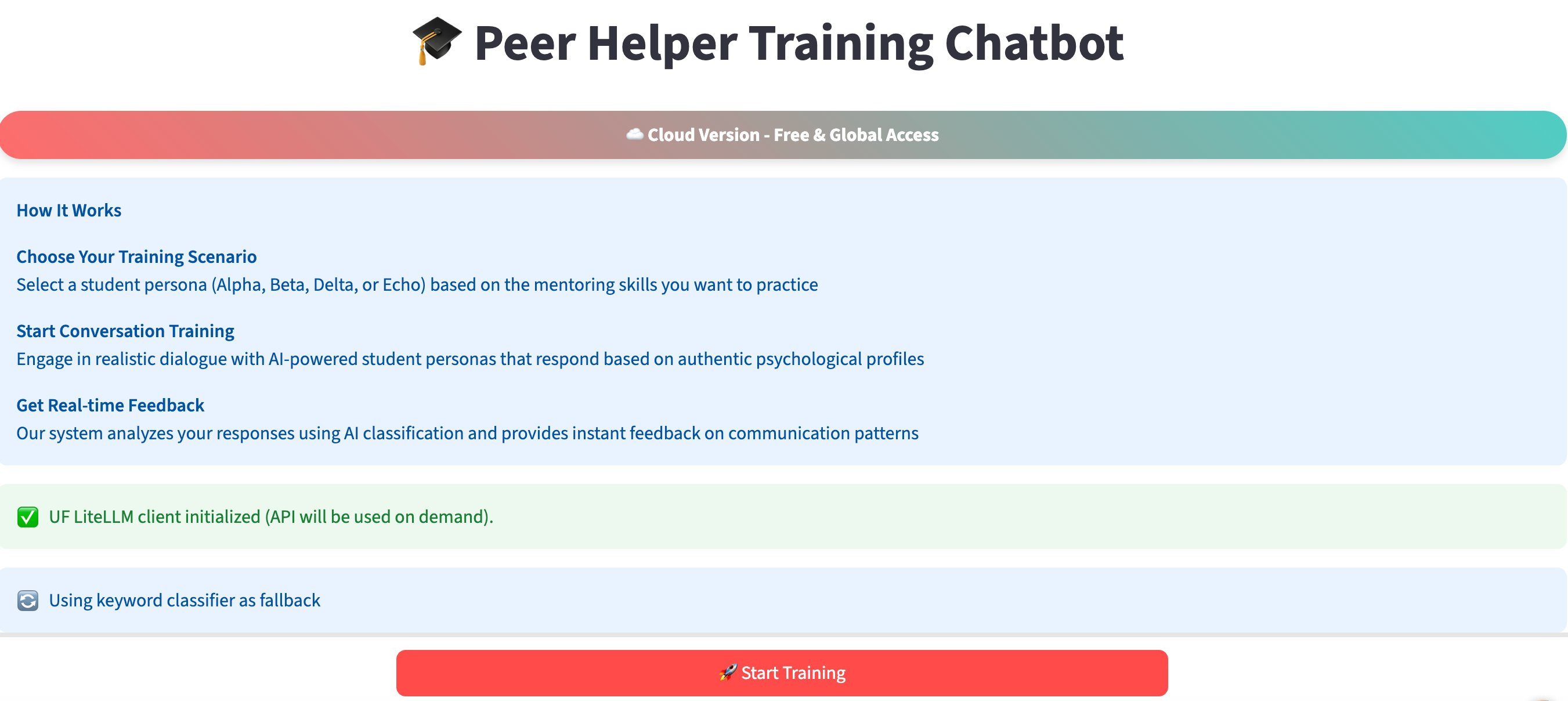}
\caption{PEER HELPER welcome page introducing the training 
chatbot and its basic use.}
\label{fig:onboarding}
\end{figure}

\subsection{Technical Architecture Supporting Training Workflow}
\label{subsec:architecture}

\begin{figure*}[t]
\centering
\img[width=\textwidth]{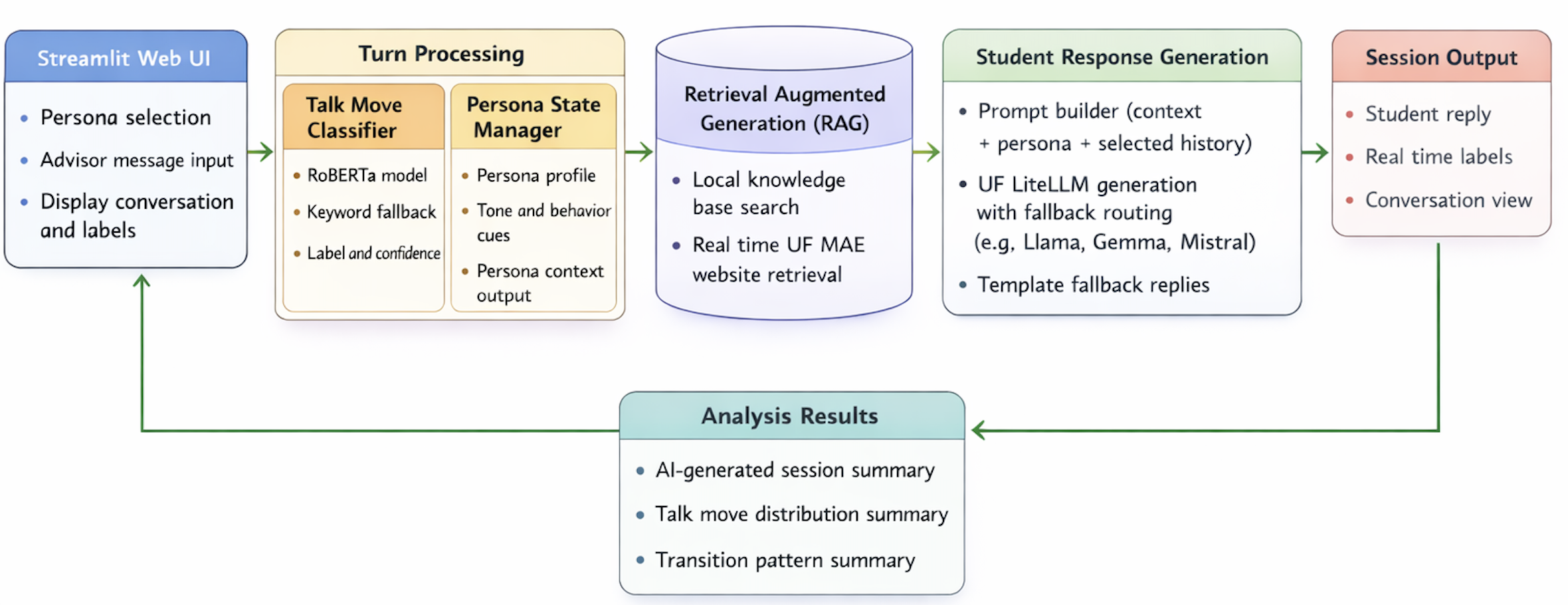}
\caption{Technical architecture of PEER HELPER showing the runtime pipeline from turn processing to session-level analytics.}
\label{fig:architecture}
\end{figure*}

The technical architecture (Figure~\ref{fig:architecture}) is designed to reliably support each workflow phase. Setup requires session initialization and persona configuration. Practice requires low-latency classification and contextually appropriate response generation. Debrief requires session data aggregation and analytics computation. The architecture thus enables rather than drives the pedagogical cycle.

\subsubsection{Turn Processing: Intent Classification and Persona Management}
Each turn triggers two parallel functions: intent labeling and persona-state tracking.

\paragraph{Intent classification and deployment modes}
The talk-move classifier is implemented as a RoBERTa-based transformer fine-tuned on peer-mentoring dialogue. To support deployment flexibility, the system provides two inference modes: (i) \emph{local model loading} where the RoBERTa checkpoint is loaded into the application runtime for low-latency inference when memory permits, and (ii) \emph{the HuggingFace Inference API} when local loading is unavailable due to resource constraints. If transformer-based inference fails, the system falls back to a keyword-based classifier to preserve real-time labeling. When evidence is weak or ambiguous, the system incorporates recent-turn intent distribution (history-weighted handling) to stabilize predictions and reduce oscillations.

\paragraph{Persona state manager}
The persona state manager maintains consistent simulated-student behavior across turns by tracking conversation context, emotional tone cues, and help-seeking tendencies associated with the selected persona. This state is used to constrain and shape student responses so that multi-turn dialogue remains aligned with the persona profile rather than drifting toward generic chatbot interaction.

\subsubsection{Retrieval-Augmented Generation and Grounding} When enabled, retrieval-augmented generation (RAG) combines two complementary retrieval strategies: a \emph{local knowledge base} for static advising resources and
\emph{real-time web retrieval} for current institutional information.

\paragraph{Local knowledge base}
Semantic similarity search (SentenceTransformers) over
structured knowledge sources curated from hand-authored
advising guidance documents (covering communication
strategies, academic planning, and career support),
program-specific FAQs, scenario-based advising content,
and content retrieved from the institutional department
website including degree requirements, course offerings,
academic policies, and student resources. These sources
are loaded as structured JSON and retrieved via
keyword-based search to provide contextually relevant
advising information and example dialogue patterns used
to maintain pedagogical realism.

\paragraph{Real-time web retrieval}
Keyword-triggered retrieval from an institutional department website for policy- and resource-related questions where information currency is important.

Retrieved passages are ranked, merged, and deduplicated to form compact context blocks injected into generation prompts. This grounding is intended to reduce hallucination and improve institutional relevance.

\subsubsection{Response Generation with Model Routing and Fallback}
Student responses are generated via an institution-hosted LLM gateway accessed through an OpenAI-compatible client. To improve reliability when model availability varies, the system uses a ranked routing strategy.

\paragraph{Primary routing}
Attempt generation using preferred models (e.g., Llama-family, Gemma-family, Mistral-family) ranked by latency and reliability.

\paragraph{Automatic retry}
If a model fails due to retriable errors, route to the next model in the ranked list.

\paragraph{Template fallback}
If all LLM routes fail, activate a heuristic recovery module that selects a persona-matched template reply based on the semantic content of the advisor message (e.g., encouragement, clarification, planning, exploration).

This layered design maintains workflow continuity even under transient infrastructure failures, preserving the practice flow state critical to effective learning.

\subsubsection{Prompt Construction and Context Management}
Each generation prompt combines: (1) the current advisor message, (2) persona constraints (tone, behavioral cues, and scenario boundaries), (3) retrieved context snippets (when enabled), and (4) selected conversation history via \emph{smart history selection}. Rather than including a fixed number of past turns, this strategy prioritizes the most relevant recent messages up to a configured limit, reducing prompt length while preserving coherence in longer sessions.

\subsubsection{Session Logging and Analytics}
All conversation data (advisor and student turns, classifications, confidence scores) flows to a centralized session log. Post-session, the analysis module computes talk-move distributions and transition patterns for visualization in the debrief panel.

\subsection{System Deployment and Usability}
\label{subsec:deployment}

PEER HELPER is deployed as a cloud-based web application requiring no authentication, minimizing adoption barriers for pilot testing and evaluation. The onboarding interface (Figure~\ref{fig:onboarding}) provides a transparent entry point for persona selection and session start, and displays readiness indicators for key services (e.g., generation client initialized, classifier ready).

The interface supports the full training loop with minimal cognitive overhead: Setup displays persona descriptions; Practice shows multi-turn dialogue with real-time talk-move badges; Debrief presents conversation-level analytics for reflection. Visible status indicators help users understand whether the system is ready to run the session, supporting adoption in peer-advising programs where trainees have limited time for tool familiarization.

\section{Method of Assessment}
\label{sec:method}

This section reports a formative evaluation of PEER HELPER based on user feedback. The goal was to examine feasibility, usability, and perceived pedagogical value, and to collect actionable feedback to guide iterative refinement.

\subsection{Participants and Context}
\label{subsec:participants}

We collected feedback from eleven respondents ($n = 11$) representing diverse stakeholder perspectives: peer advisors ($n = 6$), students ($n = 3$), staff ($n = 1$), and faculty ($n = 1$). Respondents self-identified their role via the feedback form. This formative assessment was conducted in a real-world exploratory setting (demonstration sessions and independent trial use) rather than a controlled laboratory study. To reduce speculative or outdated ratings, the feedback form included a recency check: respondents who had not used the tool within the last seven days were instructed to discontinue the survey.

Peer advisors were recruited from the MAE Peer Advisor Meeting and completed the survey following a structured demonstration session. The sample includes both the intended end-user group (peer advisors) and broader stakeholders, enabling feedback on both advising-specific utility and general usability.

\subsection{Assessment Instrument: Post-Use Feedback Form}
\label{subsec:instrument}

We administered a brief post-use survey titled ``PEER HELPER Training Chatbot -- Short Feedback Form'' to capture perceived usability, scenario realism, training value, feedback quality, and improvement priorities. The instrument contains four parts:

\paragraph{Section A: Background}
Respondents reported their role (peer advisor/mentor, student, faculty/staff, or other), approximate time spent using the tool ($<$5 min, 5--10 min, 10--20 min, 20--30 min, $>$30 min), and whether they had used the tool within the last seven days.

\paragraph{Section B: Likert-scale ratings (1--5)}
Using a 5-point agreement scale (1 = strongly disagree, 5 = strongly agree), respondents rated six statements assessing: ease of use, scenario realism, perceived practice value, usefulness of feedback/reflection features, clarity of the training flow (scenario $\rightarrow$ conversation $\rightarrow$ reflection), and willingness to recommend the tool for peer-advisor training.

\paragraph{Section C: Open-ended feedback}
Two prompts collected qualitative input: (C1) the most helpful part of the tool and (C2) one improvement to prioritize first.

\paragraph{Section D: Peer-advisor block}
For respondents identifying as peer advisors/mentors, the form includes perceived preparedness (1--5), willingness to reuse (Yes/Maybe/No), and an explanation for Maybe/No.

\subsection{Procedure}
\label{subsec:procedure}

Participants used PEER HELPER in a brief exploratory session. They selected a student persona, started a practice session, conducted a short multi-turn role play by typing advisor responses, and then ended the session to view the debrief panel. During practice, the interface
displayed real-time talk-move labels with confidence scores as intent badges alongside the dialogue transcript (Figure~\ref{fig:practice_ui}). Upon session completion, the debrief panel presented an AI-generated session summary, talk-move distributions, and question-answer pair analysis (Figure~\ref{fig:ui-analytics}). Sessions typically lasted 10--20 minutes. Immediately after use, respondents completed the feedback form online (approximately 5--10 minutes).

\subsection{Data Analysis}

Given the formative sample size ($n = 11$), analysis focused on descriptive summaries and actionable themes rather than inferential testing.

\paragraph{Likert items}
For each rating item (B1--B6), we report summary statistics (median and mean). We highlight items with consistently high agreement versus items with more variability.

\paragraph{Open-ended items}
Responses to C1 and C2 were reviewed using lightweight thematic coding. The analyst iteratively read and grouped responses to identify recurring themes related to perceived value and prioritized improvement needs. The goal was to extract actionable refinement targets rather than to estimate population parameters.

\subsection{Validity and Limitations}
\label{subsec:validity}

This study is formative rather than summative and is intended to guide tool refinement, not to establish causal training impact. The sample ($n = 11$) limits generalizability, and respondents who volunteered for early testing may hold more favorable attitudes than typical trainees. Additionally, the feedback form captures subjective perceptions (e.g., ease of use and perceived value) rather than objective measures of learning or skill transfer.

\subsection{Ethics and Data Governance}
Feedback was collected using minimal-risk procedures without requesting identifying information. Future cohort-scale studies will include formal consent and institutional ethics determination, including governance for any stored interaction logs.

\section{Results}
\label{sec:results}

We report formative findings from eleven respondents ($n = 11$), including six peer advisors, to characterize perceived usability, training value, and improvement priorities for PEER HELPER. Given the sample size, results are descriptive and intended to guide iterative design rather than establish statistical generalizations.

\subsection{Post-use ratings}
\label{subsec:ratings}

\begin{table}[t]
\centering
\caption{Post-use Likert ratings (1--5). Median and mean for each item.}
\label{tab:ratings}
\begin{tabular}{@{}p{0.55\linewidth}ccc@{}}
\toprule
\textbf{Item} & \textbf{n} & \textbf{Median} & \textbf{Mean} \\
\midrule
Ease of use & 10 & 5.0 & 4.70 \\
Scenario realism & 11 & 4.0 & 4.00 \\
Perceived practice value & 11 & 5.0 & 4.64 \\
Usefulness of feedback/reflection features & 11 & 4.0 & 4.36 \\
Clarity of the training flow (scenario $\rightarrow$ conversation $\rightarrow$ reflection) & 11 & 5.0 & 4.73 \\
Likelihood of recommending the tool & 11 & 5.0 & 4.45 \\
\bottomrule
\end{tabular}
\end{table}

Across the six Likert items (1--5, strongly disagree to strongly agree), respondents reported positive perceptions of usability and training value. Table~\ref{tab:ratings} summarizes item-level means and medians. Four items achieved median ratings of 5.0, with ease of use (M~=~4.70) and training flow clarity (M~=~4.73) receiving the strongest endorsement. Scenario realism received the lowest mean (M~=~4.00, median~=~4.0), with the widest variability (range 2--5), suggesting that while most respondents found the simulated interactions plausible, peer advisors with direct advising experience identified gaps in conversational naturalness. Feedback/reflection usefulness (M~=~4.36, median~=~4.0) also indicated an opportunity to enhance label interpretability. Figure~\ref{fig:ui-analytics} shows the debrief analytics view displayed after each practice session.

Among the six peer advisors who completed Section~D, perceived preparedness received a mean of 3.67 (median~=~3.5, range 3--5), and five of six indicated willingness to reuse the tool. The moderate preparedness scores may reflect that several respondents already had multiple semesters of advising experience, reducing the perceived incremental impact of additional practice. These ratings also reflect the absence of a pre-training baseline, which would be needed to quantify skill gains attributable to PEER HELPER specifically.

\subsection{Qualitative themes: valued features}
\label{subsec:themes}

Ten of eleven respondents provided open-ended feedback. Responses to ``What was the most helpful part of the tool?'' revealed four recurring themes.

\paragraph{Theme 1: Real-time talk-move labels make strategies visible (3 of 10)}
Three respondents emphasized that real-time talk-move badges were central to the system's value because they transform implicit communication patterns into observable, immediate feedback. One described the badges as ``the soul of the system'' because they made communication strategies visible during the conversation. Another noted that real-time labels combined with debrief-level statistics made practice sessions feel structured rather than informal, producing reviewable evidence of communication behavior. A third valued the real-time feedback for making communication patterns immediately visible during practice. This convergence suggests that in-the-moment labeling supports metacognitive monitoring during active practice.

\paragraph{Theme 2: Low-stakes practice environment (3 of 10)}
Three respondents, primarily peer advisors, valued the ability to simulate advising conversations without real consequences. One wrote that it provided ``good practice to simulate talking to a student in a low stakes environment,'' and another noted the scenarios felt ``very realistic and similar to real life conversations I have already had with students during my peer advising hours.''

\paragraph{Theme 3: AI-generated feedback and conversation analysis (2 of 10)}
Two respondents explicitly praised the end-of-session AI-generated summary and per-response feedback. One appreciated specific coaching feedback such as ``gave good ideas and reassurance but a solid action plan would have been perfect,'' while another found the response quality scoring insightful for self-evaluation.

\paragraph{Theme 4: Persona variety supports diverse practice (2 of 10)}
Two respondents highlighted the value of having different student persona types (Alpha, Beta, Delta, Echo) to practice with, reflecting the real diversity of students they encounter in advising.

\subsection{Refinement priorities}
\label{subsec:refinement}

Ten of eleven respondents provided concrete suggestions for iterative improvement. Four priorities emerged:

\paragraph{Priority 1: Conversation looping and repetitive responses (4 of 10)}
Four respondents reported that the student persona would repeat nearly the same response with slightly different wording across consecutive turns, regardless of the advisor's input. One respondent specifically noted this pattern with the Alpha and Beta personas. This was the most consistently reported technical issue and points to a limitation in the response generation pipeline's ability to advance the conversation when the advisor's message resolves the student's stated concern.

\paragraph{Priority 2: Feedback interpretability and actionability (2 of 10)}
Two respondents independently identified the need for more interpretable and actionable feedback. One suggested improving explainability by attaching brief definitions or hover tooltips to talk-move badges and debrief elements, noting that this would ``significantly reduce cognitive load for new users and make labels function more as training guidance rather than just classification results.'' Another suggested providing specific improvement suggestions after each advisor's turn, shifting feedback from classification toward actionable coaching.

\paragraph{Priority 3: Student persona naturalness (2 of 10)}
Two respondents noted that the simulated student communicates in too structured and articulate a manner, while real students are often vague, confused, or indirect. One noted the tone felt ``a little formal,'' and another suggested simulating more realistic resistance rather than immediate agreement. This priority aligns with the lower scenario realism ratings observed in the quantitative data.

\paragraph{Priority 4: Additional feature requests}
Individual respondents suggested strategy-aware alerts that provide real-time coaching when advisor strategies appear mismatched to the student's affective state (1 of 10), session history and export for longitudinal progress tracking (1 of 10), and voice input to better reflect verbal advising interactions (1 of 10).

\section{Discussion and Implications}
\label{sec:discussion}

This section interprets the formative findings and considers implications for peer-advisor training design, implementation, and evaluation.

\subsection{Why Real-Time Talk-Move Feedback Matters}

Three of ten respondents who provided open-ended feedback emphasized the value of making advising strategies observable during the conversation. This aligns with learning science on feedback effectiveness: powerful feedback is specific, timely, and actionable~\cite{hattie2007}. PEER HELPER's real-time talk-move badges provide behavior-level signals during practice, supporting metacognitive monitoring, a core mechanism in self-regulated learning~\cite{zimmerman2002}. In peer-advisor training contexts where facilitator time is limited, lightweight in-the-moment cues can provide scalable support for deliberate practice rather than open-ended chat.

\subsection{Clarity of the SRL-Inspired Workflow as an Adoption Enabler}
Training flow clarity received one of the highest ratings (M~=~4.73, median~=~5.0), suggesting that the Setup--Practice--Debrief loop is intuitive for both peer advisors and broader stakeholders. A repeatable loop lowers onboarding overhead and supports repeated rehearsal without extensive facilitator staging. This structure also mirrors an SRL cycle (intention setting, performance with feedback, and reflection), which supports durable learning and skill internalization~\cite{bransford2000}.

\subsection{Scenario Realism as the Primary Improvement Target}
Scenario realism received the lowest mean rating (M~=~4.00) and widest variability, driven by two related issues identified in the qualitative data: conversation looping and overly formal student responses. Peer advisors with direct experience were particularly attuned to these gaps. Addressing response repetition likely requires improvements to the response generation pipeline (e.g., conversation-state tracking to advance dialogue when the advisor resolves the student's concern), while improving naturalness involves adjusting persona framing to produce more hesitant, indirect, and contextually varied student language. These findings suggest that realism is not primarily a content issue but a conversational dynamics issue.

\subsection{Interpretability and Actionability as the Next Bottleneck}
Feedback utility received a median rating of 4.0 (M~=~4.36), suggesting that classification alone is insufficient for training. Users need support in interpreting what labels imply and how to adjust strategy. Suggestions such as brief badge tooltips and optional strategy-aware nudges indicate a shift from \emph{monitoring} to \emph{coaching}. Making the conceptual model explicit through short definitions and examples can help novices interpret labels and select appropriate strategies, promoting deeper processing from feedback~\cite{chi2009}. Importantly, such enhancements should remain lightweight and dismissible to preserve trainee autonomy and avoid interrupting practice flow.

\subsection{Design Considerations for Human-Centered Implementation}
PEER HELPER is not intended to replace facilitator-led coaching. Rather, it can supplement training by increasing practice frequency, standardizing exposure to common scenarios, and producing artifacts (logs and analytics) that support facilitator-guided debriefs. At the same time, LLM-enabled role play introduces risks (e.g., overconfidence in automated feedback, persona stereotyping, and errors in institution-specific information). Human-centered deployment, therefore, benefits from clear framing (practice tool, not policy authority), transparent grounding strategies, and thoughtful governance of conversation logs (privacy, retention, and access).

\subsection{Implications for Evaluation and Deployment}
These formative results motivate continued evaluation that moves beyond perceived usefulness to measurable behavioral outcomes. The inclusion of peer advisors in this assessment provides initial evidence of feasibility with the target user group, and the moderate preparedness scores (M~=~3.67) suggest the tool may be most impactful for newer advisors entering training. Interaction logs enable quantification of (i) talk-move distributions and diversity over repeated sessions, (ii) transition patterns and responsiveness to simulated student needs, and (iii) alignment between trainee strategies and practice goals over time. Surveys can complement logs with perceived preparedness and self-efficacy measures, supporting future studies connecting chatbot rehearsal to observable advising behavior.


\section{Limitations and Future Work}

This assessment has several limitations. First, the sample ($n = 11$) limits generalizability, and respondents who volunteered for early testing may hold more favorable attitudes than typical trainees. Second, the instrument captures self-reported perceptions rather than objective measures of advising skill or transfer to authentic contexts. Third, the tool's perceived impact may vary with prior advising experience; future evaluations should examine differences between novice and experienced advisors. Fourth, the RAG component relies on institution-specific 
knowledge sources requiring ongoing curation; generalizability to other programs would require adaptation to local advising contexts and institutional policies.


\section{Conclusion}
\label{sec:conclusion}

This paper presented PEER HELPER, an AI-enabled role-play system designed to provide scalable peer-advisor training through structured rehearsal, real-time talk-move feedback, and post-session reflection. Formative results from eleven respondents, including six peer advisors, indicate positive perceived usability and training value. Ease of use and training flow clarity received the strongest endorsement, while scenario realism emerged as the primary improvement target, driven by conversation looping and overly formal student responses. Stakeholder-identified priorities (reducing response repetition, improving feedback interpretability, enhancing persona naturalness, and supporting session history) provide a concrete, evidence-based roadmap for iterative refinement.

\bibliographystyle{IEEEtran} 
\bibliography{FIE}

\end{document}